\documentclass[11pt,a4paper,twoside,groupcitations]{article}
\usepackage[]{latexsym,amsmath,amssymb,upgreek}
\usepackage[]{epsfig}
\usepackage{color}
\usepackage{braket}
\usepackage{graphicx}
\usepackage{bm}
\usepackage{cite}
\usepackage{pgfplots}
\pgfplotsset{compat=1.18}
\newcommand{\be}{\begin{eqnarray}}
\newcommand{\ee}{\end{eqnarray}}
\def\beq{\begin{equation}}
\def\eeq{\end{equation}}

\newcommand{\lp}{\ell_{\rm p}}
\newcommand{\mpl}{m_{\rm p}}

\title{\bf Quantum geometry and thermodynamics of the coherent state Schwarzschild--AdS black hole}

\author{Wenbin~Feng$^{a}$\thanks{E-mail: wenbin.feng@haut.edu.cn}
\\
\\
$^a${\em School of Physics and Advanced Energy, }
\\
\\
{\em Henan University of Technology, Zhengzhou 450001, China.}
\\
}

\begin{document}
\maketitle
\begin{abstract}
We construct a coherent state quantum-corrected geometry
 of the Schwarzschild--AdS (SAdS) black hole.
The construction uses the Fock representation of a massless scalar field,
with the coherent state chosen so that its mean geometry approximates the classical SAdS metric;
the resulting geometry has an integrable singularity at its center.
We study the thermodynamics of this quantum-corrected black hole in the extended phase space,
focusing on the Hawking temperature, the heat capacity,
and the isotherms in the pressure–horizon-radius plane.
Quantum corrections change the thermodynamics qualitatively:
the Hawking temperature to decrease as the horizon shrinks,
with a minimum temperature enforced by the condition that the horizon enclose the quantum core,
so that evaporation ends in a thermodynamically stable remnant of finite mass.
The heat capacity undergoes two sign changes,
passing from a locally stable remnant phase to a classical unstable phase,
and eventually recovering the stable behavior of a macroscopic SAdS black hole.
The pressure–horizon-radius isotherms also contain a new critical point,
absent in the classical solution,
with an inflection reminiscent of a van der Waals fluid.
\end{abstract}
\section{Introduction}

\label{S:intro}

\setcounter{equation}{0}

Ever since black hole physics began, considerable attention has been devoted to
resolving black hole curvature singularities~\cite{Hawking:1973} and understanding their thermodynamic
properties~\cite{Bardeen:1973,Bekenstein:1973},
and resolving the former remains a central goal of quantum gravity.
Among the many attempts to quantise gravity, the corpuscular
approach~\cite{Dvali:2011aa,Dvali:2013eja} offers a prescription
in which geometry emerges at suitable (macroscopic) scales
from the underlying (microscopic) quantum field theory of gravitons.
This approach has inspired~\cite{Casadio:2016zpl} the coherent state quantization of gravity~\cite{Casadio:2021eio},
in which the spacetime manifold and geometry emerge through a creation process from an absolute vacuum,
formally represented by Minkowski spacetime.
The resulting coherent states reproduce solutions of the classical Einstein equations
as closely as possible~\cite{Muck:2013orm,Berezhiani:2021zst,Oriti:2021oux}.
A key feature of this construction is that it provides a concrete mechanism for resolving black hole singularities:
black holes in this framework contain a quantum core described by coherent states of gravitons,
and since coherent states cannot contain gravitons of arbitrarily short wavelengths,
the classical central singularity is replaced by an integrable singularity.
Within this approach, black holes and their associated quantum-corrected geometries have been analysed,
including cases with electric charge~\cite{Casadio:2022ndh}, rotation~\cite{Casadio:2023iqt},
and a positive cosmological constant~\cite{Giusti:2021shf},
together with their horizon properties~\cite{Feng:2025nai} and
potential observational signatures~\cite{Urmanov:2024qai,Errehymy:2026med,Errehymy:2026vhl}.

The replacement of the classical central singularity by a finite-size quantum core
also modifies the geometry near the horizon,
and hence the thermodynamic quantities that are derived from 
that geometry~\cite{Casadio:2021eio,Feng:2024bsx,Casadio:2023pmh}.
A natural and concrete question is therefore how quantum corrections alter the thermodynamics,
particularly the phase structure established for anti-de Sitter (AdS) black
holes~\cite{Hawking:1983qai}.
In AdS spacetime, the conformal boundary provides an effective confining box,
enabling a stable large black hole to coexist in thermal equilibrium with a thermal gas
and to undergo the Hawking–Page transition
(for a very partial list, see Refs.~\cite{Dolan:2011xt,Peca:1998cs,
Caldarelli:1999xj,Nicolini:2011dp,Sahay:2017hlq,Xu:2019xif,DeBiasio:2020xkv,Belhaj:2020mdr,
Yan:2021uzw,Wei:2020kra,Kastor:2009wy,Belhaj:2015hha,Wei:2015iwa,Wei:2019yvs,
Xu:2020gud,Dhumuntarao:2021xxo}).
Treating the cosmological constant as a thermodynamic variable with pressure
$P \,  = \, - \, \Lambda /8 \, \pi$,
extends the thermodynamic phase space and establishes a precise analogy
between AdS black holes and ordinary fluids
(For reviews, see, e.g., Refs.~\cite{Kubiznak:2016qmn,Mann:2025xrb,Wei:2026upy}).
Within this framework, charged AdS black holes exhibit van der Waals (VdW)-type critical behaviour,
with critical points marked by a divergence of the specific heat at constant pressure
and by critical exponents that coincide with mean-field
theory~\cite{Chamblin:1999tk,Chamblin:1999hg,Kubiznak:2012wp}.
For Kerr–AdS black holes, the critical exponents have been found to coincide
with those of the Weiss ferromagnet~\cite{Tsai:2011gv}, and to differ from the earlier
Reissner–Nordström–AdS assignment.
The establishment of the AdS/CFT duality~\cite{Maldacena:1997re,Witten:1998qj}
further drew attention to asymptotically AdS black holes,
where critical phenomena were subsequently
identified~\cite{Cai:1998ji,Natsuume:2010vb,Sahay:2010wi,Wu:2000id}.

The structure already established for classical AdS black holes
supplies a benchmark against which the effects of coherent-state corrections can be assessed.
Specifically, we ask how such corrections modify
the local thermodynamic behaviour of Schwarzschild--AdS black holes,
and to this end we construct a coherent-state black-hole solution in AdS spacetime.
The construction employs the Fock representation of quantum field theory,
with quantum states treated as excitations above an absolute vacuum
and chosen so that the mean geometry approximates the classical Schwarzschild--AdS black-hole solution.
We then analyse the resulting geometry and thermodynamics in the extended phase space,
with the negative cosmological constant acting as a pressure.
This paper is organised as follows. 
Section 2 briefly reviews how coherent states of a massless scalar field
reproduce a classical AdS spacetime.
Section 3 presents the new coherent state black hole solution in an AdS background,
and analyses the corresponding geometry and thermodynamics in detail.
The last section contains our concluding remarks.

\section{Reconstructing the Anti-de Sitter spacetime by coherent quantum states}
\setcounter{equation}{0}

We recall that the covering space of Anti-de Sitter space admits the static metric
\be
{\rm d} s^2_{\Lambda}
=
-\left(
1+ \frac{r^2}{L^2}
\right)
{\rm d} t^2
+
\left(
1+ \frac{r^2}{L^2}
\right)^{-1}
{\rm d} r^2
+
r^2
\left( {\rm d}  \theta^2
+{\rm sin}^2 \theta \, {\rm d} \phi^2
\right)
\ ,
\ee
with
\be
L \equiv
\left(
-\frac{3}{\Lambda}
\right)^{1/2}
\ .
\ee

A coherent-state quantum description of static, spherically symmetric geometries was
introduced for the Schwarzschild spacetime in~\cite{Casadio:2021eio}.
In this scheme, the spacetime geometry emerges as the mean field of the metric tensor
$\boldsymbol{g}_{\Lambda}\, = \, \bra{g_{\Lambda}} \hat{\bm g_{\Lambda}} \ket{g_{\Lambda}}$,
where $\ket{g_{\Lambda}}$ is a coherent state built by turning on gravitational modes that generate the
spacetime manifold out of a vacuum state $\ket{0}$.
This vacuum can be formally identified with a Minkowski geometry that describes no physical events.

For Anti-de Sitter spacetime, whose components satisfy
\be
-g_{\Lambda tt}
=
g^{rr}_{\Lambda}
=
1+V_{\Lambda} \left( r \right)
\ ,
\ee
we consider a single gravitational mode, described by a canonically normalised massless scalar field
$\Phi_{\Lambda}$ that obeys the vacuum equation of motion
\be
\square \Phi_{\Lambda}\left( t, \,r \right)
\, = \,
\left[
- \frac{\partial^2}{\partial t^2}
+
\frac{1}{r^2}
\frac{\partial}{\partial r}
\left(
r^2
\frac{\partial}{\partial r}
\right)
\right]
\Phi_{\Lambda} \left( t, \, r \right)
\, = \,
0
\ ,
\ee
where $\square$ is the d'Alembert operator of the Minkowski spacetime associated with the absolute
vacuum, and $\Phi_{\Lambda}$ is assumed to carry no angular dependence.
The normal modes take the conveniently form
\be
u_{{\Lambda}k}\left( r, \, t \right)
\, = \,
e^{- i\, k \, t}
j_{0} \left( k \, r\right)
\ ,
\label{NormalModesLambda}
\ee
where $k \, >\, 0 $ and
\be
j_{0} \left( k \, r\right)
\, = \,
\frac{{\rm sin} \left( k \, r \right)}{k \, r}
\ee
is the spherical Bessel function of order zero, which satisfies the orthogonality relation
\be
4 \, \pi \, \int_{0}^{\infty}
r^2 \, {\rm d} r \,
j_{0} \left(  k \, r \right) \,
j_{0} \left(  p \, r \right) \,
= \,
\frac{2 \, \pi^2}{k^2} \,
\delta \left( k-p \right)
\ .
\ee
The quantum field operator and its conjugate momentum read
\footnote{Units with $c\, = \, 1$ and the reduced Planck constant $\hbar \, = \, \ell_{\rm p} m_{\rm p}$,
where $\ell_{\rm p} $ is the Planck length and $m_{\rm p}$ the Planck mass, 
so that $G_{\rm N}= \ell_{\rm p} / m_{\rm p}$}
\begin{align}
\hat{\Phi}_{\Lambda} \left(  t ,\,  r \right) \, & = \int_{0}^{\infty}
\frac{k^2 \, {\rm d} k}{2\, \pi^2} \,
\sqrt{  \frac{\hbar}{2\, k}  } \,
\left[
\hat{a}_{{\Lambda}k} \, u_{{\Lambda}k}\left(  t ,\,  r \right) \,
+ \hat{a}_{{\Lambda}k}^{\dagger} \, u_{{\Lambda}k}^{\ast}\left(  t ,\,  r \right) \,
\right] \label{Phi}
\\
\hat{\Pi}_{\Lambda} \left(  t ,\,  r \right) \, & = i \, \int_{0}^{\infty}
\frac{k^2 \, {\rm d} k}{2\, \pi^2} \,
\sqrt{  \frac{\hbar \, k}{2}  } \,
\left[
\hat{a}_{{\Lambda}k} \, u_{{\Lambda}k}\left(  t ,\,  r \right) \,
- \hat{a}_{{\Lambda}k}^{\dagger} \, u_{{\Lambda}k}^{\ast}\left(  t ,\,  r \right) \,
\right] \label{Pi}
\ ,
\end{align}
which satisfy the equal time commutation relations,
\be
\left[
\hat{\Phi}_{\Lambda} \left(  t ,\,  r \right) \,  ,
\hat{\Pi}_{\Lambda} \left(  t ,\, s \right) \,
\right]
\, = \,
\frac{i \, \hbar}{4 \, \pi \, r^2}
\delta \left( r\, - \, s \right)
\ ,
\ee
provided the creation and annihilation operators obey the commutation rules
\be
\left[
\hat{a}_{{\Lambda}k}  \,  ,
 \hat{a}_{{\Lambda}p}^{\dagger}\,
\right]
\, = \,
\frac{2 \, \pi^2}{k^2}
\, \delta \left( k\, - \, p \right)
\ .
\ee

The Fock space of quantum states then follows in the usual way from the vacuum defined by
$\hat{a}_{{\Lambda}k}  \, \ket{0} \, = \, 0 $ for all $k \, > \, 0$,
which we identify with a Minkowski spacetime devoid of any matter source and without
gravitational excitations.
Classical configurations emerge in the quantum theory as coherent states,
here eigenstates of the annihilation operators, that is
\be
\hat{a}_{{\Lambda}k}  \, \ket{g_{\Lambda}}
\, = \,
g_{{\Lambda}k} \,
e^{i \, \gamma_{{\Lambda}k} \, \left( t \right) }
\, \ket{g_{\Lambda}}
\ ,
\ee
and can be written as
\be
\ket{g_{\Lambda}} \, = \,
e^{-N_{\Lambda} / 2} \,
{\rm exp} \left\{
\int_{0}^{\infty} \frac{k^2 \, {\rm d} k}{2 \, \pi^2} \,
g_{{\Lambda}k} \, \hat{a}_{{\Lambda}k}^{\dagger}
\right\}
\ket{0}
\ ,
\ee
where the total occupation number reads
\be
N_{\Lambda}
\, = \,
\int_{0}^{\infty}
\frac{k^2 \, {\rm d} k}{2 \, \pi^2} \,
g_{{\Lambda}k}^2
\ .
\label{occupationNumberLambda}
\ee
In particular, we are interested in those $\ket{g_{\Lambda}}$ for which the expectation value of the quantum field
$\hat{\Phi}_{\Lambda}$ reproduces the metric function
\be
\sqrt{\frac{\ell_{p} }{m_{p}}} \,
\bra{g_{\Lambda}} \, \hat{\Phi}_{\Lambda} \left(t, \, r \right) \, \ket{g_{\Lambda}}
\, = \,
V_{\Lambda} \left( r \right)
\ ,
\label{ExpectationValueLambda}
\ee
where
\be
V_{\Lambda} \left( r \right)
\, = \,
- \frac{\Lambda \, r^2}{ 3 }
\label{VLambda}
\ .
\ee
From the expansion~\eqref{Phi}, we obtain
\be
\bra{g_{\Lambda}} \, \hat{\Phi}_{\Lambda} \left(t, \, r \right) \, \ket{g_{\Lambda}}
\, = \,
\int_{0}^{\infty}
\frac{k^2 \, {\rm d} k}{2 \, \pi^2} \,
\sqrt{\frac{2\, \ell_{p} \, m_{p} }{k}} \,
g_{{\Lambda}k} \,
{\rm cos} \left[ \gamma_{{\Lambda}k}\left( t \right) - k \, t \right]
j_{0} \left( k \, r \right)
\ .
\ee
If we write the metric function $V_{\Lambda} $ as
\be
V_{\Lambda} \left( r \right)
\, = \,
\int_{0}^{\infty}
\frac{k^2 \, {\rm d} k}{2 \, \pi^2} \,
\tilde{V}_{\Lambda} \left( k \right) \,
j_{0} \left( k \, r \right)
\ ,
\ee
by expanding the function \eqref{VLambda} on the spherical Bessel functions, we have
\be
\begin{aligned}
\tilde{V}_{\Lambda} \left( k \right)
\, &= \,
- \frac{4}{3} \, \pi \, \Lambda \,
\int_{0}^{\infty} \,
r^2 \, {\rm d} r \,
j_{0} \left( k \, r \right) \,
r^2
\\
\, &= \,
\frac{2\, \pi \, i}{3 \, k} \,
\Lambda \,
\int_{0}^{\infty} \,
r^3 \, {\rm d} r \,
e^{i \, k \, r}
\\
\, &= \,
- \frac{4\, \pi^2 \, \Lambda}{3 \, k} \,
\delta^{\left( 3 \right)}
\left( k \right)
\ ,
\end{aligned}
\ee
where $\delta^{\left( 3 \right)} $ is the third derivative of the Dirac delta distribution.

We then find
\be
\gamma_{{\Lambda}k}
\left( t \right) \,
= \,
k \, t
\ ,
\ee
and the eigenvalues that determine the AdS coherent state $\ket{ g_{\Lambda}}$ would be given by
\be
g_{{\Lambda}k}
\, = \,
\sqrt{\frac{k}{2}} \,
\frac{ \tilde{V}_{\Lambda} \, \left(  k \right)} { \ell_{p} }
\ ,
\ee
but the total occupation number \eqref{occupationNumberLambda} of the state $\ket{ g_{\Lambda}}$,
determined by $g_{{\Lambda}k}^2 \, \sim \left[ \delta^{\left( 3 \right)} \left( k \right) \right]^2 $,
is not well-defined.
The coherent state can be regularised, for example in~\cite{Meert:2025cct}, by replacing
\be
 \delta \left( k \right)
\, \rightarrow \,
\frac{R_{\infty}  }{\sqrt{\pi}   }\, e^{-k^2 \, R_{\infty}^2 }
\label{delta}
\ ,
\ee
where $R_{\infty} \gg 0$ acts as an IR cut-off scale associated with the (possibly) infinite
spatial volume.
This yields
\be
\tilde{V}_{\Lambda{\rm IR}}
\, = \,
-\frac{16 }{3} \,
\, \pi^{3/2} \, \Lambda    \,
\left( 3 \, R_{\infty}^5- \, 2 \,  k^2 \, {R_{\infty}^7} \right) \,
e^{-k^2  \,  R_{\infty}^2}
\label{tildeVLambda}
\ ,
\ee
and the regularised eigenvalues in the coherent state $\ket{ g_{\Lambda} }$ correspondingly read
\be
g_{{\Lambda}  k {\rm IR}}
\, = \,
-\frac{16 \, \sqrt{\pi^3 \, k} \, \Lambda}{3\, \sqrt{2} \, \ell_{p}  } \,
\left( 3 \, R_{\infty}^5- \, 2 \,  k^2 \, {R_{\infty}^7} \right) \,
e^{ - k^2  \,  R_{\infty}^2}
\ ,
\ee
The total occupation number in the coherent state so defined is given by
\be
\mathcal{N}_{ \Lambda {\rm IR}}
\, = \,
\int_{0}^{\infty}
\frac{k^2 \, {\rm d} k}{2 \, \pi^2} \,
g_{{\Lambda}k}^2
= \,
\frac{8 \, \pi \, \Lambda^2 \,  R_{\infty}^6 }{3 \, \ell_{p}^2 }
\ .
\ee
Since $L^2 \, = \, - 3/ \Lambda$, we find that
\be
\mathcal{N}_{ \Lambda {\rm IR}}
\, \sim \,
\frac{R_{\infty}^{6}}{ \ell_{p}^2 \, L^4}
\ee
diverges as the square of a spatial volume measured in units of $\ell_{p} \, L^{2}$.

The quantum corrected metric function can now be evaluated,
\be
V_{ \Lambda {\rm IR}}
\, = \,
\int_{0}^{\infty} \,
\frac{k^2 \, {\rm d} k}{2 \, \pi^2} \,
j_{0} \left( k \, r \right) \,
\tilde{V}_{ \Lambda {\rm IR}} \left( k  \right) \,
\, = \,
-\frac{\Lambda}{3} \,
r^2 \,
e^{- \frac{ r^2}{4 \, R_{\infty}^{2} }}
\ .
\ee
Formally, taking the limit $ R_{\infty} \, \rightarrow \, \infty$ recovers the exact classical expression \eqref{VLambda},
but no well-defined quantum state $\ket{ g_{\Lambda} }$ in such a limit.

The (necessary) regularisation introduced above yields the quantum corrected metric
\be
{\rm d} s^2_{\Lambda}
\, = \,
- \left( 1-\frac{\Lambda}{3} \,
r^2 \,
e^{- \frac{r^2}{4 \,  R_{\infty}^{2} }}  \right)
\, {\rm d} t^2
+
\left( 1-\frac{\Lambda}{3} \,
r^2 \,
e^{- \frac{  r^2}{4 \,  R_{\infty}^{2}}}  \right)^{-1}
\, {\rm d} r^2
+
r^2 \, {\rm d} \Omega^2
\ .
\label{metricLambda}
\ee
Note that the metric above does not solve the vacuum Einstein equations with $\Lambda$.
This can be verified immediately by substituting~\eqref{metricLambda} into the Einstein equations
and taking the trace, which gives
\be
R_{ \Lambda {\rm IR} }
\, = \,
\frac{\Lambda}{12} \,
e^{-\frac{r^2 }{4 \,  R_{\infty}^{2} }} \,
\left(
48 \, - \,
18\frac{r^2 }{   R_{\infty}^{2} }
\, + \,
\frac{r^4}{   R_{\infty}^{4 } }
\right)
\ ,
\label{scalarcurvatureLambda}
\ee
where $R_{ \Lambda {\rm IR} }$ is the scalar curvature of the spacetime.
At large $r$ ($r \, > \, R_{\infty}$), the metric~\eqref{metricLambda} approaches asymptotically Minkowski
faster than any power, as the exponential decay of the scalar curvature
$R_{ \Lambda {\rm IR} }$~\eqref{scalarcurvatureLambda} for $r \rightarrow \infty$ makes explicit.

\section{Quantum Schwarzschild--AdS black holes}
\setcounter{equation}{0}

We now consider the Schwarzschild--AdS (SAdS) metric, which in general relativity reads
\be
{\rm d} s^2
\, = \,
- f\left( r \right) \, {\rm d} t^2
+ \frac{{\rm d} r^2}{f\left( r \right)}
+ r^2 \, {\rm d} \Omega^2
\ ,
\label{SAdSMetric}
\ee
where $f \, = \, 1 \, + \, 2 \, V_{\rm SAdS}$ and
\be
V_{\rm SAdS}
\, = \,
- \,
\frac{G_{\rm N} \, M}{r}
\, - \,
\frac{\Lambda \, r^2}{6}
\label{SAdS}
\ .
\ee
This spacetime possesses a single horizon at $r \, = \, r_{+}$, where $f \, \left( r_{+} \right) = \, 0$.

Applying the same coherent state construction to the metric~\eqref{SAdSMetric} amounts to
replacing the mean field equation~\eqref{ExpectationValueLambda} by
\be
\sqrt{\frac{\ell_{p} }{m_{p}}} \,
\bra{g} \, \hat{\Phi}_{\rm SAdS} \left(t, \, r \right) \, \ket{g}
\, = \,
V_{\rm SAdS} \left( r \right)
\ ,
\label{ExpectationValueSAdS}
\ee
where $\hat{\Phi}_{\rm SAdS}$ satisfies the free field equation
\be
\square \Phi_{\rm SAdS}\left( t, \,r \right)
\, = \,
\left[
- \frac{\partial^2}{\partial t^2}
+
\frac{1}{r^2}
\frac{\partial}{\partial r}
\left(
r^2
\frac{\partial}{\partial r}
\right)
\right]
\Phi_{\rm SAdS} \left( t, \, r \right)
\, = \,
0
\ ,
\label{FieldEquationSAdS}
\ee
and the state $\ket{g}$ satisfies
\be
\hat{a}_{k}  \, \ket{g}
\, = \,
g_{\rm SAdS}\left( k \right) \,
e^{i \, \gamma_{k} \, \left( t \right) }
\, \ket{g}
\ ,
\ee
The normal modes of Eq.~\eqref{FieldEquationSAdS} coincide with those
in Eq.~\eqref{NormalModesLambda}
\be
u_{{\rm SAdS}k}\left( r, \, t \right)
\, = \,
e^{- i\, k \, t}
j_{0} \left( k \, r\right)
\ ,
\label{NormalModesSAdS}
\ee
and the quantum field operator reads
\be
\hat{\Phi}_{\rm SAdS} \left(  t ,\,  r \right)
\, = \,
\int_{0}^{\infty}
\frac{k^2 \, {\rm d} k}{2\, \pi^2} \,
\sqrt{  \frac{\hbar}{2\, k}  } \,
\left[
\hat{a}_{k} \, u_{{\rm SAdS} k}\left(  t ,\,  r \right) \,
+ \hat{a}_{k}^{\dagger} \, u_{{\rm SAdS} k}^{\ast}\left(  t ,\,  r \right) \,
\right]
\ .
\ee
The expectation value of the quantum field $\hat{\Phi}_{\rm SAdS}$, which should reproduce
the classical potential, reads
\be
\bra{g} \, \hat{\Phi}_{\rm SAdS} \left(t, \, r \right) \, \ket{g}
\, = \,
\int_{0}^{\infty}
\frac{k^2 \, {\rm d} k}{2\, \pi^2} \,
\sqrt{  \frac{2 \, \ell_p \, m_{p}}{k}  } \,
g_{\rm SAdS}\left( k \right) \,
{\rm cos}
\left[
\gamma_{k} \left( t \right)  \, - \, k \, t
\right] \,
j_{0} \left( k \, r\right)
\ .
\ee

Taking the Fourier transform
\be
\hat{V}_{\rm SAdS}  \left(  k \right)
=
4 \pi \,
\int_{0}^{\infty} \,
r^2 \, {\rm d} r \,
j_{0} \left( k \, r\right) \,
\hat{V}_{\rm SAdS} \left(  r \right)
\Leftrightarrow
\hat{V}_{\rm SAdS} \left(  r \right)
\, = \,
\int_{0}^{\infty} \,
\frac{k^2 \, {\rm d} k}{2\, \pi^2} \,
j_{0} \left( k \, r\right) \,
\hat{V}_{\rm SAdS}  \left(  k \right)
\ ,
\ee
one finds
\be
\hat{V}_{\rm SAdS}  \left(  k \right)
\, = \,
\tilde{V}_{{\rm S}\Lambda}  \left(  k \right)
\, + \,
\tilde{V}_{M}  \left(  k \right)
\ ,
\ee
with
\be
\begin{aligned}
\tilde{V}_{{\rm S}\Lambda}  \left(  k \right)
\, &= \,
4 \, \pi \,
\int_{0}^{\infty} \,
r^2 \, {\rm d} r \,
j_{0} \left( k \, r\right) \,
\left(
- \frac{\Lambda \, r^2}{ 6 }
\right) \\
\, & \simeq \,
-\frac{8 \, \pi^{3/2} \, \Lambda}{3 } \,
\left( 3 \, R_{\infty}^5- \, 2 \,  k^2 \, {R_{\infty}^7} \right) \,
e^{-k^2 \,  R_{\infty}^2 }
\ ,
\end{aligned}
\ee
and
\be
\begin{aligned}
\tilde{V}_{M}  \left(  k \right)
\, &= \,
4 \, \pi \,
\int_{0}^{\infty} \,
r^2 \, {\rm d} r \,
j_{0} \left( k \, r\right) \,
\left(
- \frac{\sqrt{G_{\rm N} } \, M}{r}
\right)
\\
\, &= \,
- 4 \, \pi \,
G_{\rm N} \,
\frac{M}{k^2}
\ .
\end{aligned}
\ee
The coherent state for the SAdS solution is characterised by
\be
g_{\rm SAdS}\left( k \right)
\, = \,
\frac{1}{\ell_{p}} \,
\sqrt{\frac{k}{2 }} \,
\left[
\tilde{V}_{{\rm S}\Lambda}  \left(  k \right)
\, + \,
\tilde{V}_{M}  \left(  k \right)
\right]
\ ,
\ee
which implies that
\be
\left| g_{\rm SAdS} \right|^2
\, = \,
\frac{k}{2\, \ell_{p}^2}
\left[
\tilde{V}_{{\rm S}\Lambda} ^2
\left(  k \right)
\, + \,
\tilde{V}_{M} ^2
\left(  k \right)
\, + \,
2 \, \tilde{V}_{{\rm S}\Lambda}  \, \tilde{V}_{M}
\right]
\ .
\ee
The total occupational number of ``scalar gravitons" for the SAdS solution
with respect to the vacuum $\ket{0}$ accordingly splits into three contributions, namely
\be
N_{\rm SAdS}
\, = \,
N_{\Lambda}
\, + \,
N_{M}
\, + \,
N_{M\Lambda}
\ ,
\ee
with
\be
N_{\Lambda}
\, = \,
\int_{0}^{\infty} \,
\frac{k^3 \, {\rm d} k }{4\, \pi^2 \, \lp^2}
\,
\tilde{V}_{{\rm S}\Lambda}^2
\, = \,
\frac{2\, \pi \, \Lambda^2 \,  R_{\infty}^6 }{3 \, \lp^2  }
\ee
\be
N_{M\Lambda}
\, = \,
\int_{0}^{\infty} \,
\frac{k^3 \, {\rm d} k }{2 \, \pi^2 \, \lp^2}
\,
\tilde{V}_{{\rm S}\Lambda} \, \tilde{V}_{M}
\, = \,
\frac{8 \, \sqrt{\pi} \, M \, \Lambda \,  R_{\infty}^3 }{3 \, \mpl \,  \lp}
\ee
and
\be
N_{M}
\, = \,
\int_{0}^{\infty} \,
\frac{k^3 \, {\rm d} k }{4\, \pi^2 \, \lp^2}
\,
\tilde{V}_{M}^2
\ .
\ee
Notably, the number of quanta $N_{M}$ exhibits logarithmic divergences in both the
infrared (IR) and the ultraviolet (UV).
Instead of a sharp UV cut-off $k_{\rm UV} \, \sim 1/ R_{\rm s}$ used in Ref.~\cite{Casadio:2021eio},
the divergence can be regularised with a Gaussian regulator~\cite{Feng:2025nai}
\be
\begin{aligned}
\tilde{V}_{M}^{\rm q}  \left(  k \right)
\, &= \,
4 \, \pi \,
\int_{0}^{\infty} \,
r^2 \, {\rm d} r \,
j_{0} \left( k \, r\right) \,
\left(
- \frac{\sqrt{G_{\rm N} } \, M}{r}
\right)
\\
\, &\simeq \,
- 4 \, \pi \,
G_{\rm N} \,
\frac{M}{k^2}
e^{- \frac{k^2 \, R_{\rm s}^2}{4}}
\ ,
\end{aligned}
\ee
where $R_{\rm s}$ can be interpreted as the finite size of the quantum core of the system.
With this regulator, the integrals become
\be
N_{M}^{\rm q}
\, = \,
\int_{k_{\rm IR}}^{ \infty } \,
\frac{k^3 \, {\rm d} k }{4\, \pi^2 \, \lp^2}
\,
\tilde{V}_{M}^2
\, = \,
2 \, \frac{M^2}{\mpl^2} \,
\Gamma
\left[ 0,\, \frac{R_{\rm s}^2 }{2\, R_{\infty}^2} \right]
\ ,
\ee
\be
N_{\Lambda}^{\rm q}
\, = \,
\int_{k_{\rm IR}}^{\infty} \,
\frac{k^3 \, {\rm d} k }{4\, \pi^2 \, \lp^2}
\,
\tilde{V}_{{\rm S}\Lambda}^2
\, = \,
\frac{10\, \pi \, R_{\infty}^6}{ 9 \, {\rm e}^{2} \, \lp^2 \, L^4}
\ ,
\ee
and
\be
N_{M\Lambda}^{\rm q}
\, = \,
\int_{k_{\rm IR}}^{\infty} \,
\frac{k^3 \, {\rm d} k }{2 \, \pi^2 \, \lp^2}
\,
\tilde{V}_{{\rm S}\Lambda} \, \tilde{V}_{M}
\, = \,
 \frac{8 \, \sqrt{\pi} \, M \,  R_{\infty}^3}{3 \, {\rm e} \, \mpl \, \lp \, L^2}
\ ,
\ee
where $k_{\rm IR} \, =   \, 1/R_{\infty}$ is the IR cut-off introduced
in \eqref{delta}, and $\Gamma$ is the Gamma function.
The total occupation number of the SAdS coherent state is then
\be
N_{\rm SAdS}^{\rm q}
\, = \,
2 \, \frac{M^2}{\mpl^2} \,
\Gamma
\left[ 0,\, \frac{R_{\rm s}^2 }{2\, R_{\infty}^2} \right]
\, + \,
\frac{10\, \pi \, R_{\infty}^6}{9\, {\rm e}^{2} \, \lp^2 \, L^4}
\, + \,
 \frac{8 \, \sqrt{\pi} \, M \,  R_{\infty}^3}{3\, {\rm e} \, \mpl \, \lp \, L^2}
\ .
\ee

With the Gaussian regulator, the improved quantum-corrected SAdS potential reads
\be
V_{\rm SAdS}^{{\rm q}} \left( r \right)
\, = \,
-\frac{\Lambda}{6} \,
r^2 \,
e^{- \frac{ r^2}{4 \, R_{\infty}^2}}
\, - \,
\frac{G_{\rm N} \, M}{r} \,
{\rm erf}
\left( \frac{r}{R_{\rm s}} \right)
\label{Vq}
\ ,
\ee
with ${\rm erf} \left( z \right)$ being the error function.
The quantum-corrected metric function hence reads
\be
f_{\rm q} \left( r \right)
\, = \,
1 \, - \,
\frac{\Lambda}{3} \,
r^2 \,
e^{- \frac{  r^2}{4 \, R_{\infty}^2 }}
\, - \,
\frac{2 \, G_{\rm N} \, M}{r} \,
{\rm erf}
\left( \frac{r}{R_{\rm s}} \right)
\ .
\label{quantumSAdSmetric}
\ee
Consider the limit $R_{\rm s}\ll  r \ll R_{\rm \infty}$, the geometry reduces to the ordinary
Schwarzschild--AdS black hole described with the radial metric function \eqref{SAdSMetric}.

\subsection{Geometry}

We started from the condition~\eqref{ExpectationValueSAdS}, which demands the coherent
states $\ket{g}$ to reproduce the classical potential as closely as possible.
We found that no acceptable occupation numbers $g_{k}$ satisfy this requirement
at both $k \, \rightarrow \, 0$ and $k \, \rightarrow \, \infty$.
With the necessary regularisation introduced above, the resulting quantum corrected metric is
\be
{\rm d} s^2
\, = \,
- f_{\rm q} \left( r \right)
\, {\rm d} t^2
+
\frac{{\rm d} r^2}{f_{\rm q} \left( r \right)} \,
+
r^2 \, {\rm d} \Omega^2
\ .
\label{metricSAdS}
\ee
Again, the metric~\eqref{metricSAdS} does not solve the vacuum Einstein equations with $\Lambda$.

\begin{figure}[htbp]
    \centering
    \includegraphics[width=0.8\textwidth]{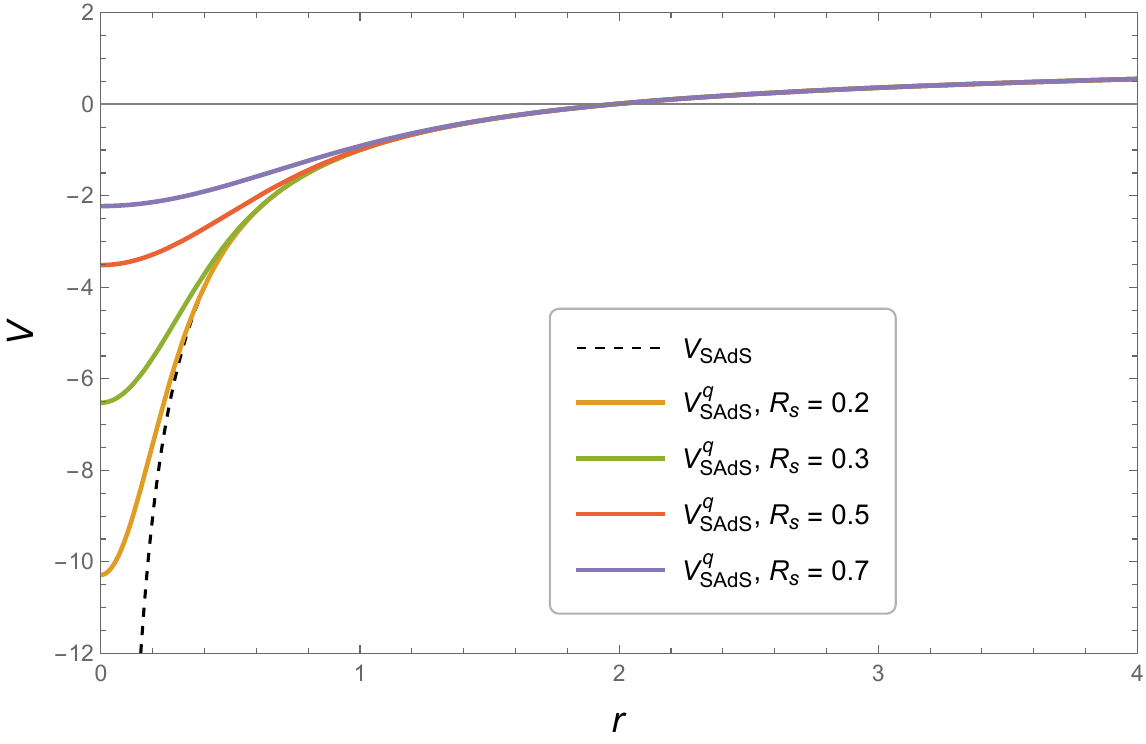}
    \caption{Quantum metric function $V_{\rm SAdS}^{{\rm q}}$ in Eq.~\eqref{Vq}
		     compared to $V_{\rm SAdS}$ in Eq.~\eqref{SAdS} for different values of $R_{\rm s}$, with fixed
		    $G_{\rm N} \, = \, M \, = \, 1$, $R_{\infty} \, = \, 10^{7}$, and $\Lambda \, = \, -0.01$.}
    \label{metric}
\end{figure}

Before discussing the geometry properties of such a new solution,
we first examine the black hole metric function behaviors.
Roughly, Fig.~\ref{metric} illustrates the behaviors of the metric function, where certain parameters are fixed,
thereby reducing the parameter space.
A notable feature of this quantum-corrected geometry is that,
whenever an outer event horizon is present,
no inner Cauchy horizon forms.
This structurally excludes the mass-inflation instability that typically afflicts
regular black hole candidates with an inner horizon,
where counter-streaming radiation drives an unbounded growth of the mass function
and curvature~\cite{Poisson:1990eh}.

We can further compute the effective energy momentum tensor $T_{\mu \nu}$ sourcing the quantum corrected
metric from the Einstein tensor $G_{\mu \nu}$ and obtain the effective energy density
\be
\rho
\, = \,
T^{0}_{\, \, 0}
\, = \,
-\frac{G^{0}_{\, \, 0}}{8 \, \pi \, G_{\rm N}}
\, \simeq \,
\frac{\Lambda}{8 \, \pi \, G_{\rm N}}
\, + \,
\frac{M}{2\, \pi^{\frac{3}{2}} \, r^2 \, R_{\rm s}} \,
e^{-\frac{r^2}{R_{\rm s}^2}}
\ ,
\ee
the effective radial pressure
\be
p_{r}
\, = \,
T^{1}_{\, \, 1}
\, = \,
\frac{G^{1}_{\, \, 1}}{8 \, \pi \, G_{\rm N}}
\, = \,
- \rho
\ ,
\ee
and the effective tangential pressure
\be
p_{\perp}
\, = \,
T^{2}_{\, \, 2}
\, = \,
\frac{G^{2}_{\, \, 2}}{8 \, \pi \, G_{\rm N}}
\, \simeq \,
- \frac{\Lambda}{8 \, \pi \, G_{\rm N}} \,
e^{-\frac{r^2}{4 \, R_{\infty}^2}}
\, + \,
\frac{M}{2 \, \pi^{\frac{3}{2}} \,  R_{\rm s}^3} \,
e^{-\frac{r^2}{ R_{\rm s}^2}}
\ .
\ee

For $r \, \rightarrow 0^{+}$,
it is easy to see that the Kretschmann scalar $\mathcal{K} \, = \, R^{\mu \nu \alpha \beta}R_{\mu \nu \alpha \beta}$
for the above quantum corrected metric \eqref{metricSAdS}
\be
R^{\mu \nu \alpha \beta}R_{\mu \nu \alpha \beta}
\, \simeq \,
\frac{64 \,G_{\rm N}^2 \, M^2}{\pi \, R_{\rm s}^2 \, r^4}
\ .
\ee
It shows that the spacetime still contains a curvature singularity at $r \, = \, 0$, but the divergence of $\mathcal{K}$
is much milder than the classical Schwarzschild's $\mathcal{K}_{\rm Sch} \, = \, \mathcal{O} \left( 1/r^6 \right)$.
Furthermore, although the effective energy-momentum tensor has divergences at $r \, = \, 0$,
the volume integrals of the effective energy density and pressures are finite in any neighbourhood of $r \, = \, 0$,
i.e.
\be
\left| 4\, \pi
\int^{\epsilon}_{0}
\rho \left( \tilde{r} \right) \,
\tilde{r}^{2} \,
{\rm d} \tilde{r}
 \right|
< \infty
\quad
{\rm and}
\quad
\left| 4\, \pi
\int^{\epsilon}_{0}
p_{i} \left( \tilde{r} \right) \,
\tilde{r}^{2} \,
{\rm d} \tilde{r}
 \right|
< \infty
\ ,
\quad
\forall \epsilon >0
\ ,
\ee
where $i \, = \, \left( r, \theta , \phi \right)$.
In other words, the point $r \, = \, 0$ in our quantum corrected geometry can instead be seen as an integrable
singularity.
The existence of an integrable singularity at the center of a coherent quantum black hole was
already pointed out in Ref.~\cite{Casadio:2021eio,Antonelli:2025yol}.

For the quantum-corrected metric~\eqref{quantumSAdSmetric},
the location of horizon is given by solving the equation
\be
f_{\rm q} \left( r_{\rm h} \right)
\, = \,
0
\ .
\ee
It follows immediately that the above equation admits an event horizon if and only if
\be
R_{\rm s}
\, < \,
\frac{4 \, G_{\rm N} \, M}{\sqrt{\pi}}
\ ,
\ee
or equivalently, a horizon can exist only if the black hole mass exceeds
the minimum remnant mass determined by $R_{\rm s}$.
If we further require the quantum core to be hidden inside the actual event horizon
at $r_{\rm h}$, i.e. $R_{\rm s} < r_{\rm h}$,
we have the additional restriction on the size of the core
\be
R_{\rm s}
\, < \,
\left(
\frac{3 \, G_{\rm N} \, M \, {\rm erf} \left( 1\right)}{- \Lambda}
\right)^{\frac{1}{3}}
\approx
0.94 \, R_{\rm SAdS}
\label{hidden}
\ ,
\ee
where $R_{\rm SAdS}$ is the Schwarzschild--AdS radius.
The above bound implies that a core of size $R_{\rm s} \, = \, R_{\rm SAdS}$
could be considered as a kind of black hole mimicker
(like gravastars \cite{Mazur:2004fk}).

\subsection{Thermodynamics}

Having constructed the black hole solution~\eqref{quantumSAdSmetric}, we move on to investigate
the associated thermodynamic behaviors.
We first need to calculate the relevant quantities such as the mass and the temperature.
To obtain the corresponding expressions, we first compute the mass quantity being a function of the
horizon radius $r_{\rm h}$.
This can be obtained by solving the constraint $f_{\rm q} \left( r_{\rm h} \right)  \, = \, 0$.
Concisely,  the mass is shown to be
\be
M
\, = \,
\frac{r_{\rm h}}{2 \, {\rm erf} \left( \frac{r_{\rm h}}{R_{\rm s}} \right)} \,
\left( 1 \, - \, \frac{\Lambda}{3} \,
r_{\rm h}^2 \,
e^{- \frac{ r_{\rm h}^2}{4 \, R_{\infty}^2}} \right)
\ .
\ee
For the black hole temperature, we use the relation $T_{\rm H} \, = \, \hbar \, \kappa /\left(2 \, \pi \right)$,
where $\kappa$ is the surface gravity given by
\be
\kappa
\, = \,
\frac{1}{2} \,
\left. \frac{{\rm d} f_{\rm q} \left( r \right)}{ {\rm d} r}\right|_{r = r_{\rm h}}
\ .
\ee
The Hawking temperature is expressed as follows
\be
T_{\rm H}
\, = \,
\frac{\hbar}{4 \, \pi}
\left[
\frac{ \Lambda \, r_{\rm h}  }{6}
\left(
\frac{r_{\rm h}^2}{ R_{\infty}^2 }
\, - \, 4
 \right)
e^{- \frac{r_{\rm h}^2  }{ 4 \, R_{\infty}^2}}
\, - \,
\frac{4\,  G_{\rm N} \, M}{\sqrt{\pi} \, R_{\rm s} \,r_{\rm h} }\,
e^{- \frac{r_{\rm h}^2   }{  R_{\rm s}^2 }}
\, + \,
\frac{2 \, G_{\rm N} \, M}{r_{\rm h}^2} \,
{\rm erf}
\left( \frac{r_{\rm h}}{R_{\rm s}} \right)
\right]
\ .
\label{temperature}
\ee

\begin{figure}[htbp]
    \centering
    \includegraphics[width=0.7\textwidth]{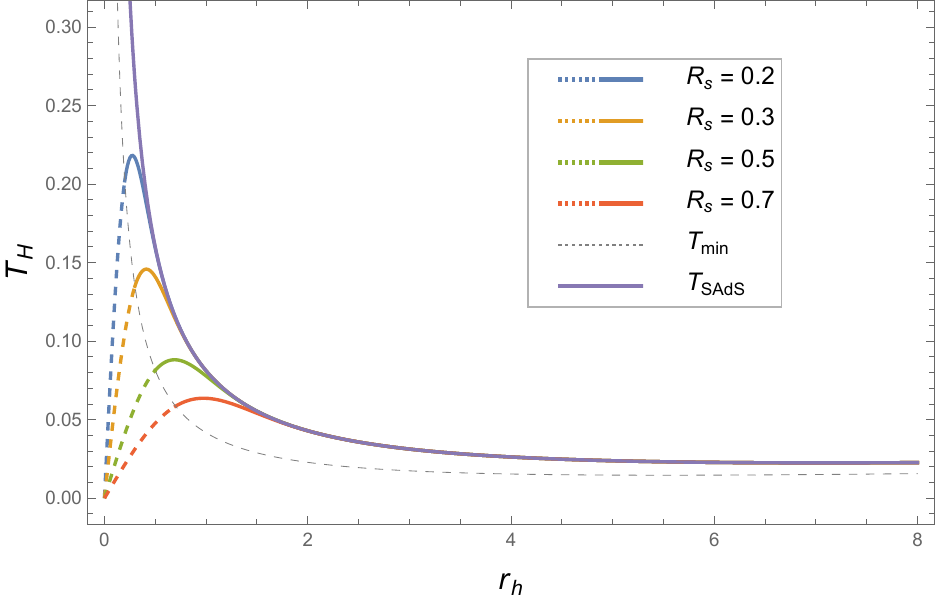}
    \caption{Temperature $T_{\rm SAdS}$ of the Schwarzschild--AdS
			black hole compared to temperature  \(T_{\rm H}\) as a function of the horizon
			 radius $r_{\rm h}$ for different values of \(R_{\rm s}\)
		     with fixed $G_{\rm N} \, = \, 1$, $R_{\infty} \, = \, 10^{7}$, and $\Lambda \, = \, -0.01$.
            The dashed curve $T_{\rm min}$ represents the physical threshold for the Hawking temperature,
            below which the event horizon fails to
            enclose the quantum core ($r_{\rm h } \leq R_{\rm s}$). }
    \label{TemperaturePlot}
\end{figure}

Fig.~\ref{TemperaturePlot} presents the Hawking temperature as a function of $r_{\rm h}$ for
different values of the $R_{\rm s}$ and representative choices of $\Lambda$ and $R_{\infty}$.
We recall that in general relativity, the temperature \(T_{\rm SAdS}\) of
the standard Schwarzschild--AdS black hole diverges as \(r_{\rm h} \rightarrow 0\).
In our model, quantum corrections instead make the temperature decrease
as \(r_{\rm h}\) becomes small.
Crucially, to ensure that the event horizon entirely
encloses the quantum coherent core,
we impose the physical constraint \(r_{\rm h} > R_{\rm s}\)
as we have discussed for Eq.\eqref{hidden}.
Consequently, as indicated by the dashed line in Fig.~\ref{TemperaturePlot},
this constraint places a lower bound \(T_{\mathrm{min}}\) on the Hawking temperature.

In the classical picture,
a negative heat capacity drives the black hole to a catastrophic evaporation.
However, in our model,
evaporation stops at a finite horizon radius for two reasons.
Quantum corrections produce an effective outward pressure,
and as the horizon approaches the quantum core ($r_{\rm h} \to R_{\rm s}$)
the heat capacity changes from negative to positive (as will be shown below).
With positive heat capacity, the black hole cools as it loses mass,
so the radiation weakens.
The constraint $r_{\rm h} \gg R_{\rm s}$ also keeps the horizon from shrinking into the core.
Evaporation therefore ends at a finite mass,
where the temperature reaches its minimum value $T_{\min}$.

The black hole therefore cannot evaporate to a singularity or to absolute zero.
It instead leaves a thermodynamically stable remnant of finite mass
and finite minimum temperature $T_{\min}$, and further collapse stops.
This can be understood as a geometric manifestation of
the third law of black hole thermodynamics,
which forbids the system from reaching absolute zero~\cite{Bardeen:1973,Wald:1997qp}.
At macroscopic scales (\(r_{\rm h} \gg R_{\rm s}\)),
quantum corrections become negligible,
and the Hawking temperature reduces to that of the
classical $\Lambda$-dominated Schwarzschild--AdS black hole.

\begin{figure}[htbp]
    \centering
    \includegraphics[width=0.8\textwidth]{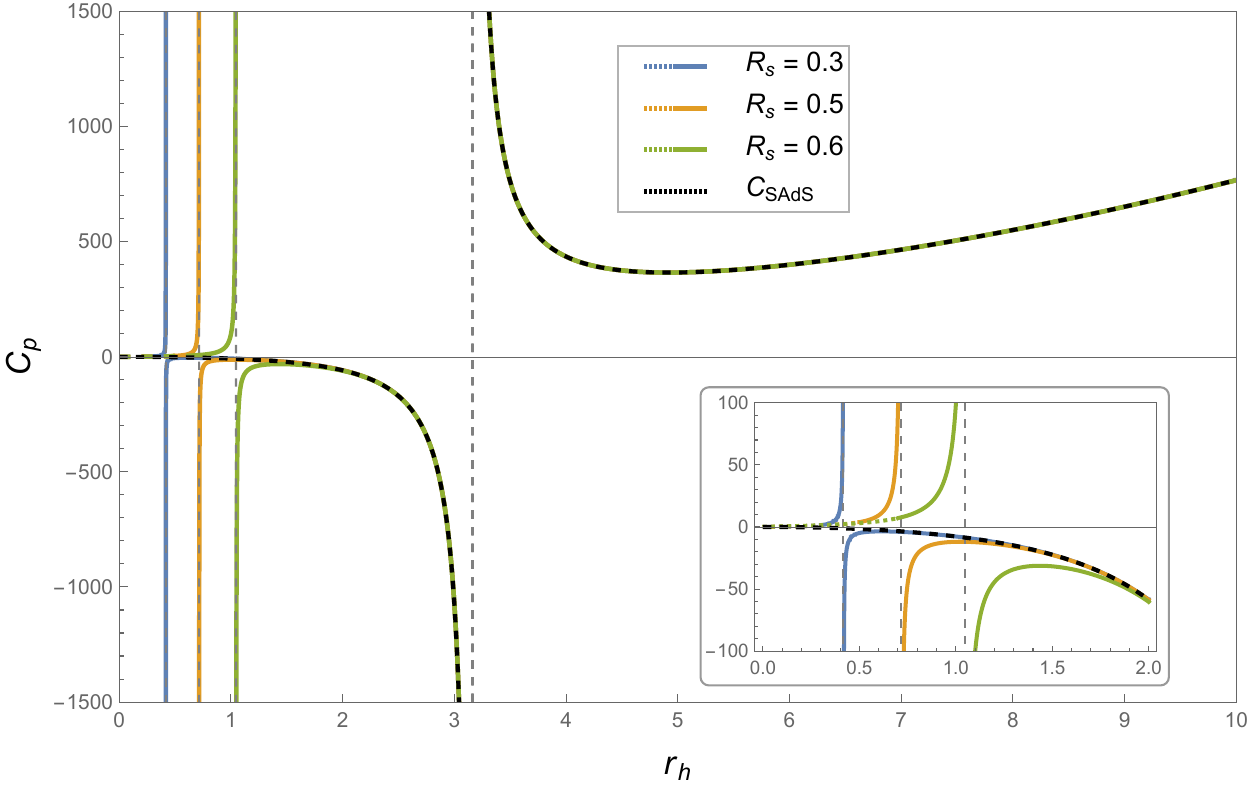}
    \caption{ Capacity $C_{\rm SAdS}$ of the Schwarzschild--AdS
			black hole compared to capacity \(C_{\rm p}\) as a function of the horizon radius $r_{\rm h}$
			for different values of \(R_{\rm s}\)
		     with fixed $G_{\rm N} \, = \, 1$, $R_{\infty} \, = \, 10^{7}$, and $\Lambda \, = \, -0.01$.  }
    \label{CapacityPlot}
\end{figure}

Having examined the thermal behavior of the black hole, we now turn to its thermodynamic local stability.
In particular, we need to compute the heat capacity via the following relation
\be
C_{\rm p}
\, = \,
\frac{\partial \, M}{\partial \, T_{\rm H}}
\ .
\ee
Using the Hawking temperature and the mass expressions, we compute their respective derivatives with
respect to the horizon radius $r_{\rm h}$ and the heat capacity is found to be
\be
\begin{aligned}
C_{\rm p}
\, &= \,
\frac{\partial_{r_{\rm h}} \, M}{\partial_{r_{\rm h}} T_{\rm H}}
\\
\, &= \,
\frac{
4 \, \pi \,
\left[
B\left(  r_{\rm h} \right) \, A'\left(  r_{\rm h} \right)
\, - \,
A\left(  r_{\rm h} \right) \,  B'\left(  r_{\rm h} \right)
\, + \,
B'\left(  r_{\rm h} \right)
\right]
}
{
A\left(  r_{\rm h} \right)  B'\left(  r_{\rm h} \right)^2
-
B'\left(  r_{\rm h} \right)^2
+
B\left(  r_{\rm h} \right)^2 A''\left(  r_{\rm h} \right)
-
B\left(  r_{\rm h} \right)
\left[
A'\left(  r_{\rm h} \right)B'\left(  r_{\rm h} \right)
-
B''\left(  r_{\rm h} \right)
+
A\left(  r_{\rm h} \right) B''\left(  r_{\rm h} \right)
\right]
}
\ ,
\end{aligned}
\ee
where
\be
A\left(  r_{\rm h} \right)
\, = \,
\frac{\Lambda}{3} \,
r_{\rm h}^2 \,
e^{- \frac{  r_{\rm h}^2}{4 \, R_{\infty}^2 }}
\ ,
\ee
and
\be
B\left(  r_{\rm h} \right)
\, = \,
\frac{2 \, G_{\rm N}}{r_{\rm h}} \,
{\rm erf}
\left( \frac{r_{\rm h}}{R_{\rm s}} \right)
\ .
\ee
Taking $\Lambda \, = \, 0$, we recover the expression relative to the Schwarzschild black hole given
by $C_{\rm p} \, = \, - \, 2 \pi \, r_{\rm h}^2$.
In Fig.~\ref{CapacityPlot}, we illustrate $C_{\rm p}$ as a function of $r_{\rm h}$ for several values of $R_{\rm s}$.
The sign of the heat capacity is known to determine the stability of the corresponding black-hole solutions:
a locally stable thermodynamic system has $C_{\rm p} \, > \, 0$,
whereas $C_{\rm p} \, < \, 0$ signals an unstable solution.

We can observe that at extremely small $r_{\rm h}$, the quantum coherent state corrections dominate completely.
The heat capacity $C_{\rm p}$ is positive, and the system behaves as a stable remnant with positive heat capacity,
which reflects the stability induced by quantum-corrections.
As $r_{\rm h}$  increases, the heat-capacity curve becomes discontinuous
at the first critical value $r_{\rm h} \, = \, r_{\rm h}^{\rm c_{1}}$,
exactly where the temperature curve reaches a local maximum (i.e., $\partial T_{\rm H}/\partial r_{\rm h} \, = \, 0$).
Across this point the heat capacity changes from positive to negative,
so the black hole passes from a locally stable small $r_{\rm h}$ branch to a thermodynamically unstable branch.
As $r_{\rm h}$ increases further, classical gravitational attraction begins to dominate and
the quantum corrections gradually weaken.
The negative heat capacity is the same qualitative behaviour as
in the standard Schwarzschild--AdS black hole.
At a second critical value $r_{\rm h} \, = \, r_{\rm h}^{\rm c_{2}}$,
$C_{\rm p}$  diverges again and changes from negative to positive,
at the point where the temperature reaches a local minimum ($\partial T_{\rm H}/\partial r_{\rm h} \, = \, 0$).
Beyond this point, the cosmological constant $\Lambda$ dominates,
and the system regains thermodynamic stability,
returning to the thermodynamic behavior of the classical large Schwarzschild--AdS black hole.

We now investigate the $P  -  r_{\rm h}$ isotherms of the black hole system to gain further insights into its
thermodynamic properties.
We begin by establishing the thermodynamic equation of state.
In the extended phase space, this equation is formulated by treating the cosmological
constant $\Lambda$ as the thermodynamic pressure
\be
P
\, = \,
-\frac{\Lambda}{8 \, \pi}
\ .
\ee
This identification not only provides a more complete thermodynamic description,
but also favours the emergence of non-trivial phase structures and critical phenomena
similar to those encountered in classical thermodynamic systems, such as VdW fluids.

\begin{figure}[htbp]
    \centering
    \includegraphics[width=0.8\textwidth]{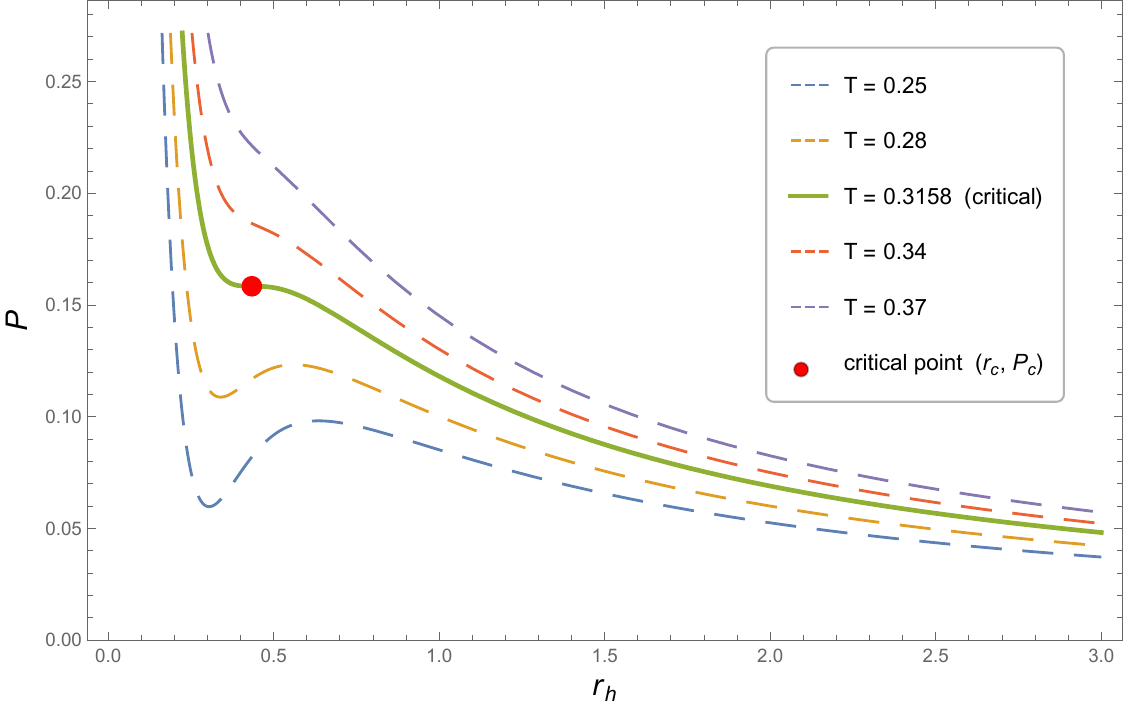}
    \caption{$P–r_{\rm h}$ isotherms for different values of $T$
		     with fixed $G_{\rm N} \, =  \, 1$, $R_{\infty}  \, = \, 10^{7}$, and $R_{\rm s} \, = \, 0.2$.}
    \label{PressurePlot}
\end{figure}

Using the temperature and the pressure expressions, we find the following state equation
\be
P
\left( r_{\rm h}, T_{\rm H}\right)
\, = \,
\frac{
K'\left(  r_{\rm h} \right)
\, + \,
4 \, \pi \, T_{\rm H} \, K\left(  r_{\rm h} \right)}
{8\, \pi \, G_{\rm N} \,
\left[
g'\left(  r_{\rm h} \right) \, K \left(  r_{\rm h} \right)
\, - \,
g\left(  r_{\rm h} \right) \, K' \left(  r_{\rm h} \right)
 \right]}
\ ,
\ee
where
\be
g\left(  r_{\rm h} \right)
\, = \,
\frac{A\left(  r_{\rm h} \right)}{\Lambda}
\, = \,
\frac{r_{\rm h}^2}{3} \,
e^{- \frac{  r_{\rm h}^2}{4 \, R_{\infty}}}
\ ,
\ee
and
\be
K\left(  r_{\rm h} \right)
\, = \,
\frac{B\left(  r_{\rm h} \right)}{2 \, G_{\rm N}}
\, = \,
\frac{1}{r_{\rm h}} \,
{\rm erf}
\left( \frac{r_{\rm h}}{R_{\rm s}} \right)
\ .
\ee
The $P  -  r_{\rm h}$ isotherms in Fig.~\ref{PressurePlot} exhibit the VdW structure.
The critical isotherm at $T \, = \, T_{\rm c}$ has an inflection point
at $\left( r_{\rm h}, P \right) \, = \, \left( r_{\rm c}, P_{\rm c} \right)$,
where the tangent is horizontal.
This point marks the termination of phase-transition behaviour.
For $T \, > \, T_{\rm c}$, the isotherms are monotonic,
and the black hole remains in a single thermodynamic phase with no phase transition.
Below  $T_{\rm c}$, each isotherm oscillates and includes an unstable thermodynamic region.
The steeply decreasing branch at small horizon radii corresponds to an effective repulsive force
generated by quantum coherent effects, which supports a locally stable microscopic ``remnant phase”;
the intermediate positive-slope branch corresponds to the classically gravitationally
unstable phase with negative heat capacity;
and the gently decreasing branch at large radii corresponds to the thermodynamically stable classical
large Schwarzschild--AdS black hole phase.

\section{Conclusions and outlook}
\setcounter{equation}{0}

We have constructed a quantum-corrected Schwarzschild--AdS black hole geometry
within the coherent state quantization of gravity.
A massless scalar field in the Fock representation is used,
with the coherent state chosen
so that its mean geometry approximates the classical Schwarzschild--AdS metric;
at macroscopic scales the resulting metric function reduces to the classical one.
The central singularity is replaced by a finite-size quantum core built from coherent states of gravitons.
Although the Kretschmann scalar still diverges at the origin,
the divergence is weaker than in the classical Schwarzschild case,
and the volume integrals of the effective energy density and pressures remain finite.
The origin can therefore be regarded as an integrable singularity.

Quantum corrections change the thermodynamics qualitatively.
In the classical Schwarzschild--AdS solution, the Hawking temperature diverges
as \(r_{\rm h}\to0\), whereas in the coherent state geometry, it decreases as the horizon shrinks.
 Because the horizon must enclose the quantum core, \(r_{\rm h}>R_{\rm s}\),
 the temperature is bounded below by \(T_{\min}\); Hawking radiation therefore
 ceases at this finite temperature, and the black hole cannot evaporate to a
 singularity but leaves a thermodynamically stable remnant of finite mass
 and minimum temperature \(T_{\min}\),
 a behaviour that can be read as a geometric manifestation of the third law of black hole thermodynamics.
 The heat capacity reflects this interpolation: positive and locally stable for the small \(r_{\rm h}\) remnant,
 negative at intermediate radii as in the classical unstable case, and positive again at large \(r_{\rm h}\),
 where quantum corrections vanish and the Hawking temperature reduces to
 that of the classical \(\Lambda\)-dominated Schwarzschild--AdS black hole.
 In the extended phase space this modified structure produces a new critical point,
 marked by an inflection in the $P- r_{\rm h}$ isotherms and absent from the classical solution,
 analogous to that of a van der Waals fluid.

Several directions for further development can be foreseen.
The mean-geometry approximation and the infrared regularization of
the coherent state leave open how the results depend on the regularization scheme,
and whether the new critical point survives a more refined treatment.
Moreover, it would also be interesting to extend the analysis to charged and rotating AdS black holes,
where the classical phase structure is richer,
and to examine the holographic interpretation of the quantum-corrected thermodynamics
within the AdS/CFT correspondence.
Finally, the finite temperature remnant and its thermodynamic stability suggest observational
and cosmological implications that deserve further study.

\section{Acknowledgments}

We thank Professor Roberto Casadio for fruitful  comments and discussions.


\begin{thebibliography}{99}
%
\bibitem{Hawking:1973}
S.~W.~Hawking and G.~F.~R.~Ellis,
``The Large Scale Structure of Space–Time,''
 (Cambridge University Press, Cambridge, 1973)
%
%
%
%
%
\bibitem{Bardeen:1973}
 J.~M.~Bardeen, B.~Carter and S.~W.~Hawking,
``The Four laws of black hole mechanics,''
Commun. Math. Phys. \textbf{31} (1973)  161.
%
%
%
%
\bibitem{Bekenstein:1973}
J.~D.~Bekenstein,
``Black holes and entropy,''
Phys. Rev. D \textbf{7} (1973) 2333.
%
%
%
%
\bibitem{Dvali:2011aa}
G.~Dvali and C.~Gomez,
``Black Hole's Quantum N-Portrait,''
Fortsch. Phys. \textbf{61} (2013) 742
[arXiv:1112.3359 [hep-th]].
\bibitem{Dvali:2013eja}
G.~Dvali and C.~Gomez,
``Quantum Compositeness of Gravity: Black Holes, AdS and Inflation,''
JCAP \textbf{01} (2014) 023
[arXiv:1312.4795 [hep-th]].
\bibitem{Casadio:2016zpl}
R.~Casadio, A.~Giugno and A.~Giusti,
``Matter and gravitons in the gravitational collapse,''
Phys. Lett. B \textbf{763} (2016) 337
[arXiv:1606.04744 [hep-th]].
\bibitem{Casadio:2021eio}
R.~Casadio,
``Geometry and thermodynamics of coherent quantum black holes,''
Int. J. Mod. Phys. D \textbf{31} (2022)  2250128
[arXiv:2103.00183 [gr-qc]].
\bibitem{Muck:2013orm}
W.~M{\"u}ck,
``Counting Photons in Static Electric and Magnetic Fields,''
Eur. Phys. J. C \textbf{73} (2013) 2679
[arXiv:1310.6909 [hep-th]].
\bibitem{Berezhiani:2021zst}
L.~Berezhiani, G.~Dvali and O.~Sakhelashvili,
``de Sitter space as a BRST invariant coherent state of gravitons,''
Phys. Rev. D \textbf{105} (2022)  2
[arXiv:2111.12022 [hep-th]].
\bibitem{Oriti:2021oux}
D.~Oriti,
``Tensorial Group Field Theory condensate cosmology as an example of spacetime emergence in quantum gravity,''
[arXiv:2112.02585 [gr-qc]].
\bibitem{Casadio:2022ndh}
R.~Casadio, A.~Giusti and J.~Ovalle,
``Quantum Reissner-Nordstr{\"o}m geometry: Singularity and Cauchy horizon,''
Phys. Rev. D \textbf{105} (2022)  124026
[arXiv:2203.03252 [gr-qc]].
\bibitem{Casadio:2023iqt}
R.~Casadio, A.~Giusti and J.~Ovalle,
``Quantum rotating black holes,''
JHEP \textbf{05} (2023) 118
[arXiv:2303.02713 [gr-qc]].
\bibitem{Giusti:2021shf}
A.~Giusti, S.~Buffa, L.~Heisenberg and R.~Casadio,
``A quantum state for the late Universe,''
Phys. Lett. B \textbf{826} (2022) 136900
[arXiv:2108.05111 [gr-qc]].
\bibitem{Feng:2025nai}
W.~Feng, A.~Giusti and R.~Casadio,
``Horizon quantum mechanics for coherent quantum black holes,''
Eur. Phys. J. Plus \textbf{140} (2025) 145
[arXiv:2408.17091 [gr-qc]].
\bibitem{Urmanov:2024qai}
A.~Urmanov, H.~Chakrabarty and D.~Malafarina,
``Observational properties of coherent quantum black holes,''
Phys. Rev. D \textbf{110} (2024)   044030
[arXiv:2406.04813 [gr-qc]].
\bibitem{Errehymy:2026med}
A.~Errehymy, Y.~Khedif, M.~Daoud, B.~Turimov, S.~Usanov, Z.~Yasakov and F.~Turaev,
``Testing coherent quantum black holes with shadows: Photon orbits and constraints from Sgr A{\ensuremath{*}} and M87{\ensuremath{*}},''
Annals Phys. \textbf{495} (2026) 170795.
\bibitem{Errehymy:2026vhl}
A.~Errehymy, Y.~Khedif, M.~Daoud, B.~Turimov, S.~Usanov, Z.~Yasakov and F.~Turaev,
``Shadow signatures and near-horizon energy accumulation in coherent quantum sine-integral black holes,''
Phys. Lett. B \textbf{882} (2026) 141019
[arXiv:2610.08841 [physics.gen-ph]].
\bibitem{Feng:2024bsx}
W.~Feng, R.~da Rocha and R.~Casadio,
``Hair and entropy for slowly rotating quantum black holes,''
Eur. Phys. J. C \textbf{84} (2024) 586
[arXiv:2401.14540 [gr-qc]].
\bibitem{Casadio:2023pmh}
R.~Casadio, R.~da Rocha, A.~Giusti and P.~Meert,
``Thermodynamic and configurational entropy of quantum Schwarzschild geometries,''
Phys. Lett. B \textbf{849} (2024) 138466
[arXiv:2310.07505 [gr-qc]].
\bibitem{Hawking:1983qai}
S.~W.~Hawking and Don N.~Page,
``Thermodynamics of Black Holes in anti-De Sitter Space,''
Commun. Math. Phys. \textbf{87}  (1983)   577.
%
%
%
\bibitem{Dolan:2011xt}
B.~P.~Dolan,
``Pressure and volume in the first law of black hole thermodynamics,''
Class. Quant. Grav. \textbf{28} (2011) 235017
[arXiv:1106.6260 [gr-qc]].
\bibitem{Peca:1998cs}
C.~S.~Peca and J.~P.~S.~Lemos,
``Thermodynamics of Reissner-Nordstrom anti-de Sitter black holes in the grand canonical ensemble,''
Phys. Rev. D \textbf{59} (1999) 124007
[arXiv:gr-qc/9805004 [gr-qc]].
\bibitem{Caldarelli:1999xj}
M.~M.~Caldarelli, G.~Cognola and D.~Klemm,
``Thermodynamics of Kerr-Newman-AdS black holes and conformal field theories,''
Class. Quant. Grav. \textbf{17} (2000) 399
[arXiv:hep-th/9908022 [hep-th]].
\bibitem{Nicolini:2011dp}
P.~Nicolini and G.~Torrieri,
``The Hawking-Page crossover in noncommutative anti-de Sitter space,''
JHEP \textbf{08} (2011) 097
[arXiv:1105.0188 [gr-qc]].
\bibitem{Sahay:2017hlq}
A.~Sahay and R.~Jha,
``Geometry of criticality, supercriticality and Hawking-Page transitions in Gauss-Bonnet-AdS black holes,''
Phys. Rev. D \textbf{96} (2017) 126017
[arXiv:1707.03629 [hep-th]].
\bibitem{Xu:2019xif}
W.~Xu, C.~Y.~Wang and B.~Zhu,
``Effects of Gauss-Bonnet term on the phase transition of a Reissner-Nordstr{\"o}m-AdS black hole in (3+1) dimensions,''
Phys. Rev. D \textbf{99} (2019)  044010.
\bibitem{DeBiasio:2020xkv}
D.~De Biasio and D.~L{\"u}st,
``Geometric Flow Equations for Schwarzschild--AdS Space-Time and Hawking-Page Phase Transition,''
Fortsch. Phys. \textbf{68} (2020) 2000053
[arXiv:2006.03076 [hep-th]].
\bibitem{Belhaj:2020mdr}
A.~Belhaj, A.~El Balali, W.~El Hadri and E.~Torrente-Lujan,
``On universal constants of AdS black holes from Hawking-Page phase transition,''
Phys. Lett. B \textbf{811} (2020) 135871
[arXiv:2010.07837 [hep-th]].
\bibitem{Yan:2021uzw}
D.~W.~Yan, Z.~R.~Huang and N.~Li,
``Hawking-Page phase transitions of charged AdS black holes surrounded by quintessence,''
Chin. Phys. C \textbf{45} (2021) 015104.
\bibitem{Wei:2020kra}
S.~W.~Wei, Y.~X.~Liu and R.~B.~Mann,
``Novel dual relation and constant in Hawking-Page phase transitions,''
Phys. Rev. D \textbf{102} (2020)  104011
[arXiv:2006.11503 [gr-qc]].
\bibitem{Kastor:2009wy}
D.~Kastor, S.~Ray and J.~Traschen,
``Enthalpy and the Mechanics of AdS Black Holes,''
Class. Quant. Grav. \textbf{26} (2009) 195011
[arXiv:0904.2765 [hep-th]].
\bibitem{Belhaj:2015hha}
A.~Belhaj, M.~Chabab, H.~El Moumni, K.~Masmar, M.~B.~Sedra and A.~Segui,
``On Heat Properties of AdS Black Holes in Higher Dimensions,''
JHEP \textbf{05} (2015) 149
[arXiv:1503.07308 [hep-th]].
\bibitem{Wei:2015iwa}
S.~W.~Wei and Y.~X.~Liu,
``Insight into the Microscopic Structure of an AdS Black Hole from a Thermodynamical Phase Transition,''
Phys. Rev. Lett. \textbf{115} (2015)  111302
[erratum: Phys. Rev. Lett. \textbf{116} (2016)   169903]
[arXiv:1502.00386 [gr-qc]].
\bibitem{Wei:2019yvs}
S.~W.~Wei, Y.~X.~Liu and R.~B.~Mann,
``Ruppeiner Geometry, Phase Transitions, and the Microstructure of Charged AdS Black Holes,''
Phys. Rev. D \textbf{100} (2019)  124033
[arXiv:1909.03887 [gr-qc]].
\bibitem{Xu:2020gud}
Z.~M.~Xu, B.~Wu and W.~L.~Yang,
``Ruppeiner thermodynamic geometry for the Schwarzschild-AdS black hole,''
Phys. Rev. D \textbf{101} (2020)   024018
[arXiv:1910.12182 [gr-qc]].
\bibitem{Dhumuntarao:2021xxo}
A.~Dhumuntarao and R.~Mann,
``Criticality of lower dimensional AdSd black holes,''
Phys. Rev. D \textbf{104} (2021)   064006
[arXiv:2106.04087 [hep-th]].
\bibitem{Kubiznak:2016qmn}
D.~Kubiznak, R.~B.~Mann and M.~Teo,
``Black hole chemistry: thermodynamics with Lambda,''
Class. Quant. Grav. \textbf{34} (2017)   063001
[arXiv:1608.06147 [hep-th]].
\bibitem{Mann:2025xrb}
R.~B.~Mann,
``Black hole chemistry: The first 15 years,''
Int. J. Mod. Phys. D \textbf{34} (2025) 2542001
[arXiv:2508.01830 [gr-qc]].
\bibitem{Wei:2026upy}
S.~W.~Wei and Y.~X.~Liu,
``Topology of black hole thermodynamics: A brief review,''
Sci. China Phys. Mech. Astron. \textbf{69} (2026)  260401
[arXiv:2605.00037 [gr-qc]].
\bibitem{Chamblin:1999tk}
A.~Chamblin, R.~Emparan, C.~V.~Johnson and R.~C.~Myers,
``Charged AdS black holes and catastrophic holography,''
Phys. Rev. D \textbf{60} (1999) 064018
[arXiv:hep-th/9902170 [hep-th]].
\bibitem{Chamblin:1999hg}
A.~Chamblin, R.~Emparan, C.~V.~Johnson and R.~C.~Myers,
``Holography, thermodynamics and fluctuations of charged AdS black holes,''
Phys. Rev. D \textbf{60} (1999) 104026
[arXiv:hep-th/9904197 [hep-th]].
\bibitem{Kubiznak:2012wp}
D.~Kubiznak and R.~B.~Mann,
``P-V criticality of charged AdS black holes,''
JHEP \textbf{07} (2012) 033
[arXiv:1205.0559 [hep-th]].
\bibitem{Tsai:2011gv}
Y.~D.~Tsai, X.~N.~Wu and Y.~Yang,
``Phase Structure of Kerr-AdS Black Hole,''
Phys. Rev. D \textbf{85} (2012) 044005
[arXiv:1104.0502 [hep-th]].
\bibitem{Maldacena:1997re}
J.~M.~Maldacena,
``The Large $N$ limit of superconformal field theories and supergravity,''
Adv. Theor. Math. Phys. \textbf{2} (1998)  231
[arXiv:hep-th/9711200 [hep-th]].
\bibitem{Witten:1998qj}
E.~Witten,
``Anti de Sitter space and holography,''
Adv. Theor. Math. Phys. \textbf{2} (1998)  253
[arXiv:hep-th/9802150 [hep-th]].
\bibitem{Cai:1998ji}
R.~G.~Cai and K.~S.~Soh,
``Critical behavior in the rotating D-branes,''
Mod. Phys. Lett. A \textbf{14} (1999)  1895
[arXiv:hep-th/9812121 [hep-th]].
\bibitem{Natsuume:2010vb}
M.~Natsuume,
``Critical phenomena in the AdS/CFT duality,''
Prog. Theor. Phys. Suppl. \textbf{186} (2010) 491
[arXiv:1006.4930 [hep-th]].
\bibitem{Sahay:2010wi}
A.~Sahay, T.~Sarkar and G.~Sengupta,
``Thermodynamic Geometry and Phase Transitions in Kerr-Newman-AdS Black Holes,''
JHEP \textbf{04} (2010) 118
[arXiv:1002.2538 [hep-th]].
\bibitem{Wu:2000id}
X.~N.~Wu,
``Multicritical phenomena of Reissner-Nordstrom anti-de Sitter black holes,''
Phys. Rev. D \textbf{62} (2000) 124023.
\bibitem{Meert:2025cct}
P.~Meert, A.~Giusti and R.~Casadio,
``Quantum maximally symmetric spacetimes,''
Phys. Lett. B \textbf{867} (2025) 139613
[arXiv:2504.02786 [gr-qc]].
\bibitem{Poisson:1990eh}
E.~Poisson and W.~Israel,
``Internal structure of black holes,''
Phys. Rev. D \textbf{41} (1990) 1796.
\bibitem{Antonelli:2025yol}
T.~Antonelli, A.~Giusti, R.~Casadio and L.~Heisenberg,
``Quasinormal Modes for Coherent Quantum Black Holes,''
Fortsch. Phys. \textbf{74} (2026)  e70093
[arXiv:2505.08415 [gr-qc]].
\bibitem{Mazur:2004fk}
P.~O.~Mazur and E.~Mottola,
``Gravitational vacuum condensate stars,''
Proc. Nat. Acad. Sci. \textbf{101} (2004) 9545
[arXiv:gr-qc/0407075 [gr-qc]].
\bibitem{Wald:1997qp}
R.~M.~Wald,
``The 'Nernst theorem' and black hole thermodynamics,''
Phys. Rev. D \textbf{56} (1997) 6467
[arXiv:gr-qc/9704008 [gr-qc]].











\end{thebibliography}
\end{document}